# Parity-Time Symmetric Brewster Metasurfaces

Baiyu Gan[1,#], Boyuan Chang[1,#], Xiangyi Duan[1], Jie Luo[1,*]

[1]School of Physical Science and Technology, Soochow University, Suzhou 215006, China

*Correspondence: luojie@suda.edu.cn

[#]These authors contributed equally to this work.

**Abstract:**

Parity-time symmetry and the Brewster effect provide distinct mechanisms for reflectionless wave control, yet their interplay in metasurfaces remains largely unexplored. Here, we propose parity-time symmetric Brewster metasurfaces that support exceptional points and diabolic points in the presence of material loss and gain. The interplay between loss and gain gives rise to exceptional points associated with unidirectional reflectionlessness and enhanced sensitivity to refractive-index perturbations. By contrast, Fabry-Pérot resonance and the Brewster effect give rise to two distinct types of diabolic points, both exhibiting bidirectional reflectionlessness. Notably, the Brewster diabolic point remains pinned at the Brewster angle as the loss-gain strength varies, enabling robust low-leakage signal transmission with strongly suppressed fields between the metasurfaces. Our findings reveal distinct routes to scattering degeneracies through the interplay of parity-time symmetry and the Brewster effect, with potential applications in optical sensing and secure communication.

# I. Introduction

Parity-time (PT) symmetry has emerged as a powerful paradigm for controlling electromagnetic waves in non-Hermitian systems [1-6]. By engineering spatial distributions of loss and gain that satisfy PT symmetry, PT-symmetric metasurfaces provide a versatile platform for realizing wave phenomena that are difficult to achieve in conventional passive structures [7-20]. A prominent feature of these systems is the emergence of singularities known as exceptional points (EPs), where eigenvalues and their corresponding eigenvectors coalesce [5, 21]. EPs in metasurfaces can give rise to unidirectional reflectionlessness [8-16], which underpins wave-control functionalities such as reflectionless negative refraction [8-12], unidirectional cloaking [12, 13], and electromagnetic impurity immunity [14-16].

Reflectionless wave control can also be achieved through the Brewster effect [22-28], which eliminates reflection for transverse-magnetic (TM) polarized light at the Brewster angle of a lossless dielectric interface. However, introducing material loss or gain generally disrupts this reflectionless condition, resulting in nonzero reflection [29-32]. The recently proposed anomalous Brewster effect overcomes this limitation by exploiting anisotropic media, in which reciprocity preserves zero reflection at the Brewster angle even in the presence of absorption [33-37]. Building on this principle, Brewster metasurfaces have demonstrated ultrabroadband reflectionless wave control such as ultrabroadband absorption [35, 36]. Whereas EP-associated unidirectional reflectionlessness stems from the non-Hermitian degeneracy induced by the interplay between loss and gain, Brewster reflectionlessness is governed by polarization and angle-dependent impedance matching. These mechanisms provide distinct yet potentially complementary approaches to reflectionless wave control [28]. Although previous studies have demonstrated EP-associated unidirectional reflectionlessness and Fabry-Pérot-induced bidirectional zero reflection in PT-symmetric metasurfaces [8, 14], whether the Brewster effect can provide an additional route to reflectionless wave control in these systems and how it affects their scattering degeneracies remain unexplored.

In this work, we propose PT-symmetric Brewster metasurfaces that support both EPs and diabolic points (DPs), enabling reflectionless wave control in the presence of material loss and gain. We demonstrate that the interplay between loss and gain gives rise to EPs associated with unidirectional reflectionlessness and enhanced sensitivity to refractive-index perturbations. In contrast, two distinct types of DPs emerge from Fabry-Pérot resonance and the Brewster effect, respectively, both exhibiting bidirectional reflectionlessness. In particular, the Brewster DP is pinned at the Brewster angle, irrespective of loss and gain, enabling robust low-leakage signal transmission. Our findings connect PT symmetry and Brewster reflectionlessness to distinct scattering degeneracies, revealing their complementary potential for sensitive detection and secure optical communication.

## II. Model and scattering degeneracies

We start with a general non-Hermitian Brewster metasurface system [Fig. 1(a)], consisting of a lossy Brewster metasurface (BMS I) and a gain counterpart (BMS II), separated by a distance $d$. Each metasurface comprises a periodic array of ultrathin, nonmagnetic conductive films of thickness $t$, embedded in a dielectric host with relative permittivity $\varepsilon_{\mathrm{d}}$ and thickness $d_{\mathrm{ms}}$. The conductive films in BMS I and BMS II have opposite sheet resistances, $R_s$ and $-R_s$, respectively. With the time dependence $\mathrm{e}^{-i\omega t}$, positive and negative real sheet resistance represent loss and gain, respectively. The film thickness $t$ is much smaller than the spacing $a$ between adjacent films, which is deep-subwavelength compared with the free-space wavelength $\lambda_0$, such that $t \ll a \ll \lambda_0$. The lossy films can be realized using conductive two-dimensional materials, indium tin oxide, and metallic films [33-36, 38], while the gain counterpart could potentially be implemented using optically pumped graphene [17, 19]. The films in BMS I and BMS II are tilted by angles $\alpha_1$ and $\alpha_2$, respectively, measured with respect to the $y$ axis. Here, positive and negative tilt angles denote clockwise and anticlockwise rotations, respectively. These tilt angles play a key role in determining the symmetry properties and scattering characteristics of the system.

We consider transverse-magnetic (TM)-polarized incidence, with the magnetic field along the $z$ axis. The scattering response is described by a $2 \times 2$ scattering matrix, that relates the incoming and outgoing wave amplitudes for forward (downward) and backward (upward) incidence [14]:

$$S = \begin{pmatrix} t & r_{\mathrm{f}} \\ r_{\mathrm{b}} & t \end{pmatrix}, \tag{1}$$

where $r_{\mathrm{f/b}}$ is the reflection coefficient for forward/backward incidence; $t$ is the transmission coefficient. Since the system is reciprocal, $t$ is identical for both side incidence. The scattering coefficients can be obtained either through full-wave simulations of the structures using the finite-element software COMSOL Multiphysics or through an effective medium approximation [39]. Because the metasurfaces operate in the deep-subwavelength regime ($a \ll \lambda_0$), each can be approximately homogenized as an anisotropic medium described by an effective relative permittivity tensor [35]

$$\bar{\bar{\varepsilon}}_{\mathrm{eff},j} = \begin{pmatrix} \varepsilon_{\perp,j}\cos^2\alpha_j + \varepsilon_{\parallel,j}\sin^2\alpha_j & (\varepsilon_{\parallel,j} - \varepsilon_{\perp,j})\sin\alpha_j\cos\alpha_j & 0 \\ (\varepsilon_{\parallel,j} - \varepsilon_{\perp,j})\sin\alpha_j\cos\alpha_j & \varepsilon_{\perp,j}\sin^2\alpha_j + \varepsilon_{\parallel,j}\cos^2\alpha_j & 0 \\ 0 & 0 & \varepsilon_{\parallel,j} \end{pmatrix}, \tag{2}$$

where $\varepsilon_{\perp,j} = \frac{\varepsilon_{\mathrm{f},j}\varepsilon_{\mathrm{d}} a\cos\alpha_j}{\varepsilon_{\mathrm{f},j}(a\cos\alpha_j - t) + \varepsilon_{\mathrm{d}} t}$ and $\varepsilon_{\parallel,j} = \varepsilon_{\mathrm{d}} + \frac{\varepsilon_{\mathrm{f},j} - \varepsilon_{\mathrm{d}}}{a\cos\alpha_j}t$ are the effective relative permittivities perpendicular and parallel to the conductive films, respectively. The relative permittivity of the conductive films is given by $\varepsilon_{\mathrm{f},j} = 1 + i(-1)^{j-1}\frac{Z_0/R_s}{k_0 t}$. In the ultrathin limit ($t \ll a$), these effective parameters simplify to $\varepsilon_{\perp,j} \approx \varepsilon_{\mathrm{d}}$ and $\varepsilon_{\parallel,j} \approx \varepsilon_{\mathrm{d}} + \frac{\varepsilon_{\mathrm{f},j}}{a\cos\alpha_j}t$, with $\varepsilon_{\mathrm{f},j} \approx i(-1)^{j-1}\frac{Z_0/R_s}{k_0 t}$. Here, $Z_0$ is the impedance of free space; $k_0$ is the free-space wavenumber; $j = 1$ and $j = 2$ denote BMS I and BMS II, respectively. Within this effective medium description, the scattering coefficients can be calculated using the transfer matrix method [40] (see Appendix A).

The eigenvalues of the scattering matrix $S$ are $s_{1,2} = t \pm \sqrt{r_{\mathrm{f}} r_{\mathrm{b}}}$. They coalesce when $r_{\mathrm{f}} r_{\mathrm{b}} = 0$. However, eigenvalue coalescence alone is insufficient to establish an EP, which also requires the coalescence of their corresponding eigenvectors. This distinction can be understood by first considering a lossless (Hermitian) system, for which the scattering matrix is unitary and satisfies $SS^{+} = I$, where the $I$ is the $2 \times 2$ identity matrix. Unitarity requires the two reflection coefficients to have equal magnitudes, i.e., $|r_{\mathrm{f}}| = |r_{\mathrm{b}}|$. Consequently, if $r_{\mathrm{f}} r_{\mathrm{b}} = 0$, both reflection coefficients must vanish, i.e., $r_{\mathrm{f}} = r_{\mathrm{b}} = 0$. In this case, the scattering matrix reduces to $S = tI$, and the degenerate eigenvalues retain two linearly independent eigenvectors. The degeneracy is therefore nondefective and corresponds to a DP [41, 42]. By contrast, in a non-Hermitian system with loss and gain, the two reflection coefficients are not constrained to have equal magnitudes. One reflection coefficient can therefore vanish while the other remains nonzero, satisfying $r_{\mathrm{f}}r_{\mathrm{b}} = 0$. The scattering matrix then becomes defective, with coalesced eigenvalues and eigenvectors, giving rise to an EP associated with unidirectional reflectionlessness, with either $r_{\mathrm{f}} = 0$ or $r_{\mathrm{b}} = 0$ [3]. Furthermore, when the metasurface system satisfies PT symmetry, its scattering coefficients obey the generalized energy-conservation relation $\sqrt{R_{\mathrm{f}}R_{\mathrm{b}}} = |T - 1|$ [43], where $R_{\mathrm{f/b}} = |r_{\mathrm{f/b}}|^2$ and $T = |t|^2$, are the reflectances and transmittance, respectively. At an EP, this relation leads to $T = 1$, corresponding to the unidirectional transparency [44].

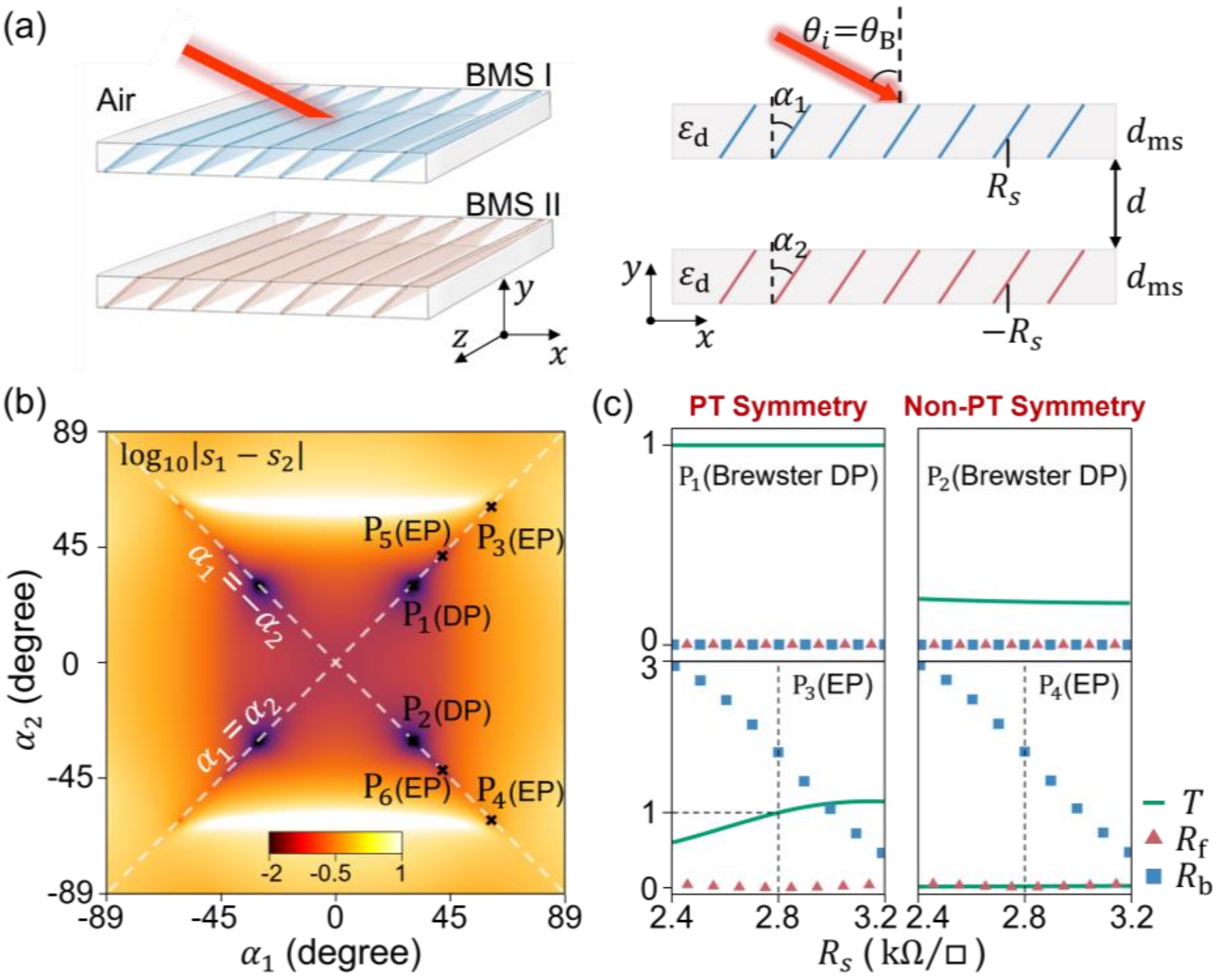

**FIG. 1.** (a) Schematic of the non-Hermitian Brewster metasurface system, comprising a lossy Brewster metasurface (BMS I) and its gain counterpart (BMS II), separated by an air gap of $d$. The conductive films in BMS I and BMS II have sheet resistances $R_s$ and $-R_s$, respectively, and are tilted by angles $\alpha_1$ and $\alpha_2$. (b) Scattering-matrix eigenvalue separation $\log_{10}|s_1 - s_2|$ as a function of $\alpha_1$ and $\alpha_2$ for $R_s = 2.8\ \mathrm{k\Omega}/\square$. Six eigenvalue-degeneracy points ($\mathrm{P}_1$-$\mathrm{P}_6$) are identified at $(\alpha_1, \alpha_2) = (30°, 30°)$, $(30°, -30°)$, $(60.53°, 60.53°)$, $(60.53°, -60.53°)$, $(40.94°, 40.94°)$, and $(40.94°, -40.94°)$. (c) Forward and backward reflectances $R_{\mathrm{f}}$ and $R_{\mathrm{b}}$, and transmittance $T$, as functions of $R_s$ for the four configurations $\mathrm{P}_1$-$\mathrm{P}_4$. In (b) and (c), other parameters are $d_{\mathrm{ms}} = \lambda_0/4$, $\varepsilon_{\mathrm{d}} = 3$, $d = 0.8\lambda_0$, $a = \lambda_0/200$, $t = a/2000$, and $\theta_i = \theta_{\mathrm{B}} = 60°$.

To investigate the scattering degeneracies of the proposed system at the Brewster angle,

we consider a representative configuration with $R_s = 2.8\ \mathrm{k\Omega}/\square$, $d_{\mathrm{ms}} = \lambda_0/4$, $\varepsilon_{\mathrm{d}} = 3$, $d = 0.8\lambda_0$, $a = \lambda_0/200$, and $t = a/2000$. Figure 1(b) shows the eigenvalue separation $\log_{10}|s_1 - s_2|$ as a function of tilt angles $\alpha_1$ and $\alpha_2$, calculated using the transfer matrix method within the effective medium approximation. The results agree well with full-wave simulations (see Appendix B). We consider TM-polarized incidence at the Brewster angle $\theta_{\mathrm{B}}$ of the dielectric host, i.e., $\theta_i = \theta_{\mathrm{B}} = \arctan\sqrt{\varepsilon_{\mathrm{d}}} = 60°$. Several eigenvalue-coalescence points (marked as $\mathrm{P}_1$-$\mathrm{P}_6$), where $s_1 = s_2$, appear along the lines $\alpha_1 = \pm\alpha_2$ (white dashed lines). We focus on four representative points: $\mathrm{P}_1$ with $(\alpha_1, \alpha_2) = (30°, 30°)$, $\mathrm{P}_2$ with $(30°, -30°)$, $\mathrm{P}_3$ with $(60.53°, 60.53°)$, and $\mathrm{P}_4$ with $(60.53°, -60.53°)$. To distinguish between EPs and DPs at these degeneracy points, we examine their reflection and transmission characteristics.

Figure 1(c) presents the reflectances $R_{\mathrm{f}}$ and $R_{\mathrm{b}}$, and transmittance $T$, as functions of the sheet resistance $R_s$ for the four configurations. At $\mathrm{P}_1$ and $\mathrm{P}_2$, both reflectances vanish, i.e., $R_{\mathrm{f}} = R_{\mathrm{b}} = 0$, irrespective of $R_s$. Their transmission characteristics, however, differ: $T = 1$ at $\mathrm{P}_1$ for all $R_s$, whereas $T \neq 1$ at $\mathrm{P}_2$. In both cases, the scattering matrix reduces to $S = tI$, and the corresponding eigenvalue degeneracies are nondefective DPs. Notably, these degeneracies persist as $R_s$ varies, indicating that their positions are pinned by the Brewster effect. We therefore refer to them as Brewster DPs, which are absent in conventional PT-symmetric metasurfaces [7-20].

The physical origin of these Brewster DPs is illustrated in Fig. 2(a). In the absence of conductive films, a TM-polarized wave incident from free space onto the dielectric host at the Brewster angle, $\theta_i = \theta_{\mathrm{B}} = \arctan\sqrt{\varepsilon_{\mathrm{d}}} = 60°$, undergoes zero reflection. The reflected and refracted waves propagate in mutually perpendicular directions, yielding a refraction angle of $90° - \theta_{\mathrm{B}} = 30°$. When ultrathin conductive films are aligned parallel to the refracted-wave direction ($\alpha = \theta_{\mathrm{B}} - 90° = -30°$), the refracted electric field is perpendicular to the films. Consequently, electromagnetic coupling to the films is suppressed [45], preserving the conventional Brewster condition [Fig. 2(a), upper panel]. In contrast, reversing the film orientation to $-\alpha$ allows the refracted wave to couple to the films, enabling energy dissipation or amplification [Fig. 2(a), lower panel]. Nevertheless, reciprocity enforces zero reflection to persist. This reflectionless phenomenon is known as the anomalous Brewster effect [33-37]. Thus, both conventional and anomalous Brewster mechanisms can sustain reflectionlessness at $\theta_i = \theta_{\mathrm{B}} = \arctan \sqrt{\varepsilon_{\mathrm{d}}} = 90^{\circ} - |\alpha|$, even in the presence of loss or gain in films.

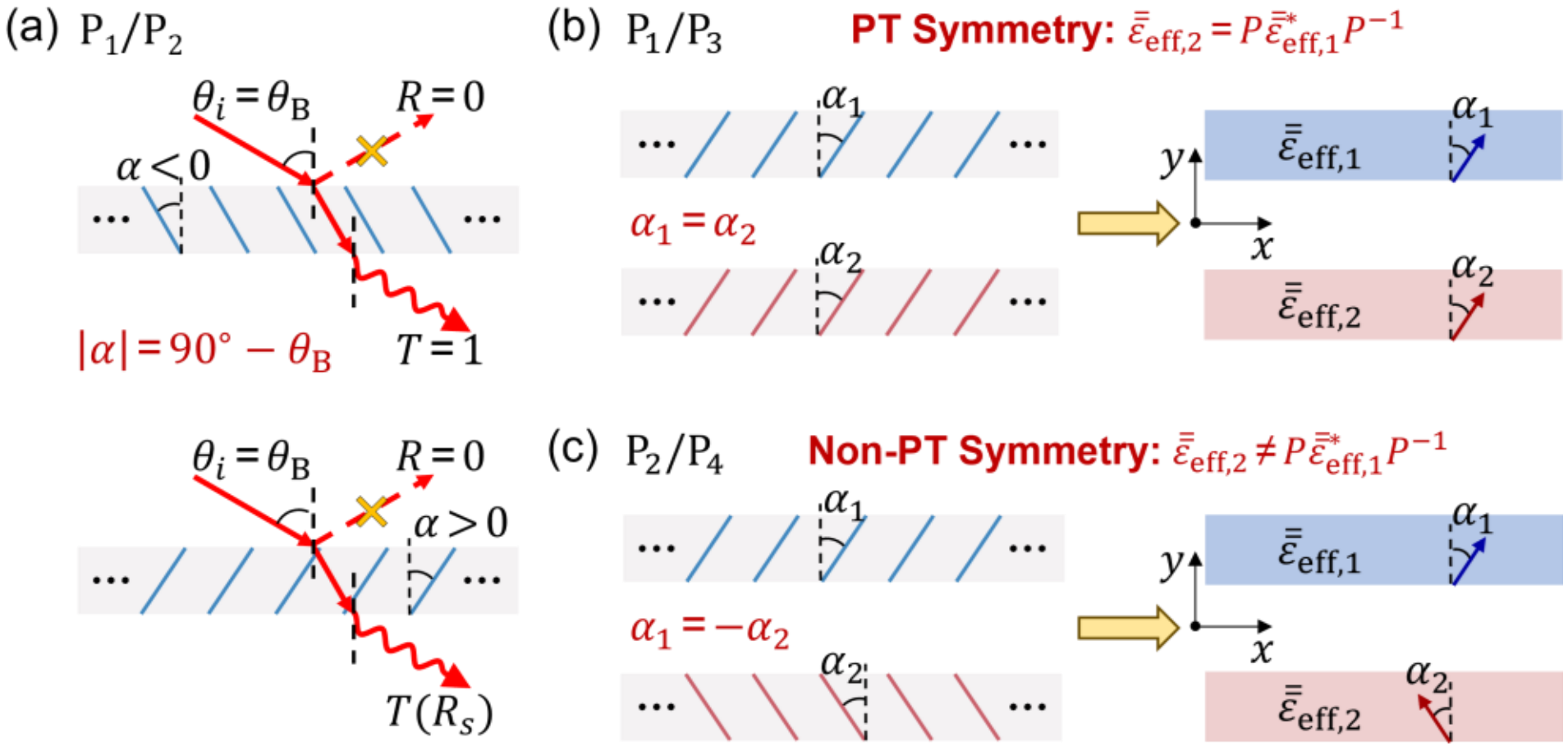

**FIG. 2.** (a) Schematics of the conventional ($\alpha < 0$, upper) and anomalous ($\alpha > 0$, lower) Brewster effects. Both mechanisms yield zero reflection at $\theta_i = \theta_{\mathrm{B}} = \arctan \sqrt{\varepsilon_{\mathrm{d}}} = 90^{\circ} - |\alpha|$, irrespective of $R_s$. The conventional Brewster effect gives $T = 1$, whereas $T$ in the anomalous Brewster case depends on $R_s$. These mechanisms account for the pinning Brewster DPs at $\mathrm{P}_1$ and $\mathrm{P}_2$. [(b) and (c)] Metasurface configurations with (b) $\alpha_1 = \alpha_2$ and (c) $\alpha_1 = -\alpha_2$, together with their effective medium models (right). The former configurations ($\mathrm{P}_1$ and $\mathrm{P}_3$) satisfy the PT symmetry condition $\bar{\bar{\varepsilon}}_{\mathrm{eff},2} = P\bar{\bar{\varepsilon}}^{*}_{\mathrm{eff},1}P^{-1}$, whereas those with $\alpha_1 = -\alpha_2$ corresponding to $\mathrm{P}_2$ and $\mathrm{P}_4$, do not.

These two Brewster mechanisms account for the formation of DPs at $\mathrm{P}_1$ and $\mathrm{P}_2$. At $\mathrm{P}_1$ ($\alpha_1 = \alpha_2 = 30°$), both BMS I and BMS II operate through the anomalous Brewster effect. The dissipation and amplification in the two metasurfaces compensate for each other, yielding $R_{\mathrm{f}} = R_{\mathrm{b}} = 0$ and $T = 1$ over all $R_s$ [Fig. 1(c)]. By contrast, at $\mathrm{P}_2$ ($\alpha_1 = -\alpha_2 = 30°$), BMS I exhibits the anomalous Brewster effect, whereas BMS II operates through the conventional Brewster effect. Consequently, although $R_{\mathrm{f}} = R_{\mathrm{b}} = 0$ is maintained, the wave couples to the conductive films only in BMS I, resulting in energy dissipation and an $R_s$-dependent transmittance below unity [Fig. 1(c)]. Notably, despite their distinct transmission characteristics, both configurations exhibit nondefective eigenvalue degeneracies because $R_{\mathrm{f}} = R_{\mathrm{b}} = 0$ at the Brewster condition $\theta_i = \theta_{\mathrm{B}} = \arctan \sqrt{\varepsilon_{\mathrm{d}}} = 90^{\circ} - |\alpha|$. These degeneracies are therefore pinned by the Brewster effect, giving rise to pinning Brewster DPs.

In contrast, at $\mathrm{P}_3$ and $\mathrm{P}_4$, only $R_\mathrm{f}$ vanishes at $R_s = 2.8\ \mathrm{k\Omega/\square}$, whereas $R_\mathrm{b}$ remains nonzero [Fig. 1(c)]. The corresponding scattering matrices are therefore defective, identifying these degeneracies as EPs associated with unidirectional reflectionlessness. The additional degeneracy points $\mathrm{P}_5$ and $\mathrm{P}_6$ at $(40.94°, \pm 40.94°)$ marked in Fig. 1(b) are also EPs, but exhibit the opposite reflectionless direction, with $R_\mathrm{b} = 0$. Despite sharing the same type of scattering degeneracy, $\mathrm{P}_3$ and $\mathrm{P}_4$ exhibit distinct transmission characteristics: $T = 1$ at $\mathrm{P}_3$, but $T \neq 1$ at $\mathrm{P}_4$. This behavior mirrors that at the Brewster DPs at $\mathrm{P}_1$ and $\mathrm{P}_2$, respectively, indicating distinct symmetry properties of their configurations.

To clarify the distinction in symmetry, we examine the effective medium models [Figs. 2(b) and 2(c)]. PT symmetry requires the effective permittivity tensor to satisfy $\bar{\bar{\varepsilon}}_\mathrm{eff}(-\mathbf{r}) = P\bar{\bar{\varepsilon}}^*_\mathrm{eff}(\mathbf{r})P^{-1}$ [46]. For the present two-dimensional system, which is translationally invariant along $z$, we adopt the parity transformation $(x, y, z) \rightarrow (-x, -y, z)$, represented by $P = \mathrm{diag}(-1, -1, 1)$. Since this parity operation exchanges BMS I and BMS II, the PT symmetry condition becomes $\bar{\bar{\varepsilon}}_\mathrm{eff,2} = P\bar{\bar{\varepsilon}}^*_\mathrm{eff,1}P^{-1}$. For the effective permittivity tensor given in Eq. (2), this condition requires $\alpha_1 = \alpha_2$. Accordingly, the configurations with $\alpha_1 = \alpha_2$, corresponding to $\mathrm{P}_1$ and $\mathrm{P}_3$, satisfy the PT symmetry condition [Fig. 2(b)]. Their scattering coefficients therefore obey the generalized energy-conservation relation $\sqrt{R_\mathrm{f} R_\mathrm{b}} = |T - 1|$, which requires $T = 1$ [Fig. 1(c)]. Importantly, this constraint is independent of the type of scattering degeneracy: it holds for both the DP at $\mathrm{P}_1$ and the EP at $\mathrm{P}_3$. By contrast, the configurations with $\alpha_1 = -\alpha_2$, corresponding to $\mathrm{P}_2$ and $\mathrm{P}_4$, feature mirror-related optical-axis orientations but do not satisfy the PT symmetry condition [Fig. 2(c)], allowing their transmittances to deviate from unity [Fig. 1(c)].

## III. Characterization of EPs and DPs

We next focus on PT-symmetric Brewster metasurfaces with $\alpha_1 = \alpha_2 = \alpha > 0$, and investigate the responses of EPs and DPs to perturbations. Specifically, we perturb the sheet resistance of BMS I by $\Delta R_s$, while keeping that of BMS II unchanged [Fig. 3(a)]. This perturbation allows us to examine the stability of the degeneracies and, in particular, to distinguish the roles of the Brewster effect, Fabry-Pérot resonance, and PT symmetry.

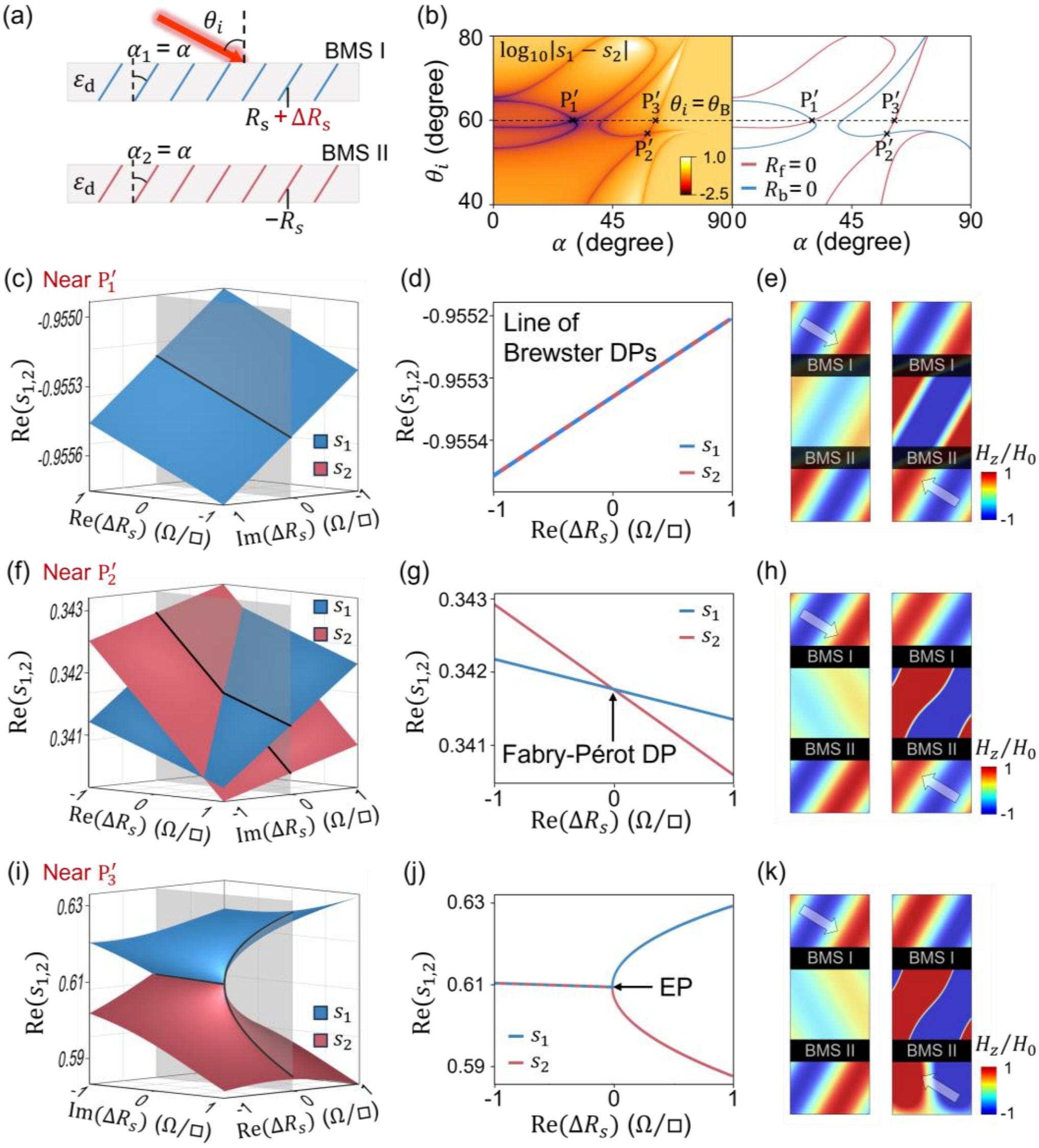

**FIG. 3.** (a) Schematic of the PT-symmetric metasurface system with $\alpha_1 = \alpha_2 = \alpha > 0$. A perturbation $\Delta R_s$ is introduced to the sheet resistance of BMS I. (b) Scattering-matrix eigenvalue separation $\log_{10}|s_1 - s_2|$ (left), and zero-reflection contours $R_\mathrm{f} = 0$ and $R_\mathrm{b} = 0$ (right), in the $(\alpha, \theta_i)$ parameter plane for $R_s = 2.8\ \mathrm{k}\Omega/\square$ and $\Delta R_s = 0$. Other parameters are the same as those in Fig. 1. Three eigenvalue-degeneracy points ($\mathrm{P}_1'$-$\mathrm{P}_3'$) are identified at $(\alpha, \theta_i) = (30°, 60°)$, $(57.67°, 56.81°)$, and $(60.53°, 60°)$, corresponding to a Brewster DP, a Fabry-Pérot DP, and an EP, respectively. (c) $\mathrm{Re}(s_{1,2})$ in the complex-$\Delta R_s$ plane near the Brewster DP at $\mathrm{P}_1'$. (d) $\mathrm{Re}(s_{1,2})$ as a function of $\mathrm{Re}(\Delta R_s)$, obtained from the intersection of the eigenvalue Riemann surfaces with the gray plane, as indicated by the black line in (c). (e) Simulated normalized magnetic field $H_z/H_0$ for forward (left) and backward (right) incidence at the Brewster DP ($\mathrm{P}_1'$). [(f)-(h)] Same as (c)-(e), respectively, but for the Fabry-Pérot DP at $\mathrm{P}_2'$. [(i)-(k)] Same as (c)-(e), respectively, but for the EP at $\mathrm{P}_3'$.

Figure 3(b) shows the scattering-matrix eigenvalue separation $\log_{10}|s_1 - s_2|$ (left panel), and zero-reflection contours $R_{\mathrm{f}} = 0$ and $R_{\mathrm{b}} = 0$ (right panel) in the ($\alpha$, $\theta_i$) parameter plane for the unperturbed system ($\Delta R_s = 0$). Here, $R_s = 2.8\ \mathrm{k}\Omega/\square$, and all other parameters are the same as those in Fig. 1. Three representative eigenvalue degeneracies are identified at $\mathrm{P}_1'$, $\mathrm{P}_2'$, and $\mathrm{P}_3'$, located at $(\alpha, \theta_i) = (30°, 60°)$, $(57.67°, 56.81°)$, and $(60.53°, 60°)$, respectively. Both $\mathrm{P}_1'$ and $\mathrm{P}_3'$ lie at the Brewster angle $\theta_i = \theta_{\mathrm{B}}$ (dashed line), and correspond to the Brewster DP and EP identified at $\mathrm{P}_1$ and $\mathrm{P}_3$ in Fig. 1(b), respectively. Their zero-reflection contours further reveal distinct scattering properties: both $R_{\mathrm{f}}$ and $R_{\mathrm{b}}$ vanish at $\mathrm{P}_1'$, whereas only $R_{\mathrm{f}}$ vanishes at $\mathrm{P}_3'$, corresponding to bidirectional and unidirectional reflectionlessness, respectively. $\mathrm{P}_2'$, by contrast, also exhibits bidirectional reflectionlessness, but occurs away from the Brewster angle. This degeneracy originates from the Fabry-Pérot resonance in air gap between the two metasurfaces, and is therefore identified as a Fabry-Pérot DP, which also exists in conventional PT-symmetric metasurfaces [14].

We first examine the response of the two DPs to the perturbation $\Delta R_s$. Figure 3(c) shows the real part of the scattering-matrix eigenvalues $\mathrm{Re}(s_{1,2})$ in the complex-$\Delta R_s$ plane near the Brewster DP at $\mathrm{P}_1'$. The corresponding eigenvalue trajectories along the black line in Fig. 3(c) are plotted as a function of $\mathrm{Re}(\Delta R_s)$ in Fig. 3(d). The black line marks the intersection of the eigenvalue Riemann surfaces with the plane $\mathrm{Im}(\Delta R_s) = 0$ (gray plane). Remarkably, the eigenvalue degeneracy persists as $\Delta R_s$ varies, demonstrating that it is pinned by the Brewster effect and does not require the system to retain PT symmetry. The Fabry-Pérot DP, in contrast, responds differently: the perturbation lifts the degeneracy, resulting in a linear splitting of the two eigenvalues, as shown in Figs. 3(f) and 3(g).

The distinct origins of the two DPs are further revealed by their field distributions. Figures 3(e) and 3(h) show the simulated normalized magnetic field $H_z/H_0$ for incidence from opposite sides, where $H_0$ is the incident magnetic-field amplitude. Both configurations exhibit bidirectional reflectionlessness, consistent with the zero-reflection conditions in Fig. 3(b). Their field distributions within the inter-metasurface gap, however, are different. At the Brewster DP, no pronounced interference pattern is observed in the air gap [Fig. 3(e)], because both metasurfaces satisfy the anomalous Brewster condition and thus suppress reflection at their respective interfaces. By contrast, the field at the Fabry-Pérot DP exhibits pronounced spatial modulation and non-planar wavefronts [Fig. 3(h)], indicating multiple reflections and the resulting wave interference within the gap. Thus, although both DPs exhibit bidirectional reflectionlessness, they originate from fundamentally different physical mechanisms.

The EP at $\mathrm{P}_3'$ exhibits a markedly different response to perturbations. As shown in Fig. 3(i), varying $\Delta R_s$ induces a pronounced separation of the eigenvalue surfaces near the EP. The corresponding eigenvalue trajectories along the black line in Fig. 3(i), plotted as a function of $\mathrm{Re}(\Delta R_s)$ in Fig. 3(j), reveal a substantially larger eigenvalue splitting than that observed near the Fabry-Pérot DP. This enhanced response highlights the greater sensitivity of the EP to perturbations and suggests its potential for sensing applications, as discussed below. Finally, the simulated field distributions in Fig. 3(k) confirm that the reflection vanishes only for forward incidence, consistent with the unidirectional reflectionlessness at the EP.

## IV. EP-enabled enhanced sensitivity

The above results reveal the enhanced sensitivity of EPs to perturbations, suggesting their potential for sensing applications. To explore this potential, we propose a refractive-index sensing scheme and compare the responses of DPs and EPs. The operating principle is illustrated in Fig. 4(a). Initially, the PT-symmetric metasurface system is tuned to either a DP or an EP, at which the forward reflection vanishes (left panel). The inter-metasurface gap is initially filled with vacuum (refractive index $n = 1$). When analyte gas enters the gap, the refractive index changes to $n = 1 + \delta n$, inducing a measurable change in the reflected power (right panel). As $\delta n$ is related to the gas concentration, this scheme offers a potential approach to low-concentration gas sensing [47].

We adopt the Brewster DP and EP configurations considered in Fig. 3 and first examine the eigenvalue response to the refractive-index perturbation $\delta n$. Figures 4(b) and 4(c) show the real part of the scattering-matrix eigenvalues $\mathrm{Re}(s_{1,2})$ in the complex-$\delta n$ plane near the Brewster DP and EP, respectively. The eigenvalue splitting is linear in $\delta n$ near the Brewster DP, whereas it exhibits a markedly stronger response near the EPs. For a clearer comparison, we consider real-valued perturbations ($\mathrm{Im}(\delta n) = 0$) and plot the eigenvalue separation $\Delta s$ (=

$|s_1 - s_2|$) versus $\delta n$ [Fig. 4(d)]. The results follow the theoretical scaling laws (dashed lines): $\Delta s \propto \delta n$ near the DP and $\Delta s \propto \delta n^{1/2}$ near the EP. The latter is consistent with the general $N$th-root dependence $\Delta s \propto \delta n^{1/N}$ for an $N$th-order EP [48, 49], and accounts for the enhanced eigenvalue splitting in the vicinity of the EP. This enhanced eigenvalue response is accompanied by a larger change in the forward reflectance $\Delta R_{\mathrm{f}}$ [17, 50, 51]. Figure 4(e) compares $\Delta R_{\mathrm{f}}$ as a function of $\delta n$ for the DP and EP configurations, revealing a larger $\Delta R_{\mathrm{f}}$ near the EP. These results demonstrate the enhanced refractive-index response near EPs and highlight their potential for high-sensitivity sensing.

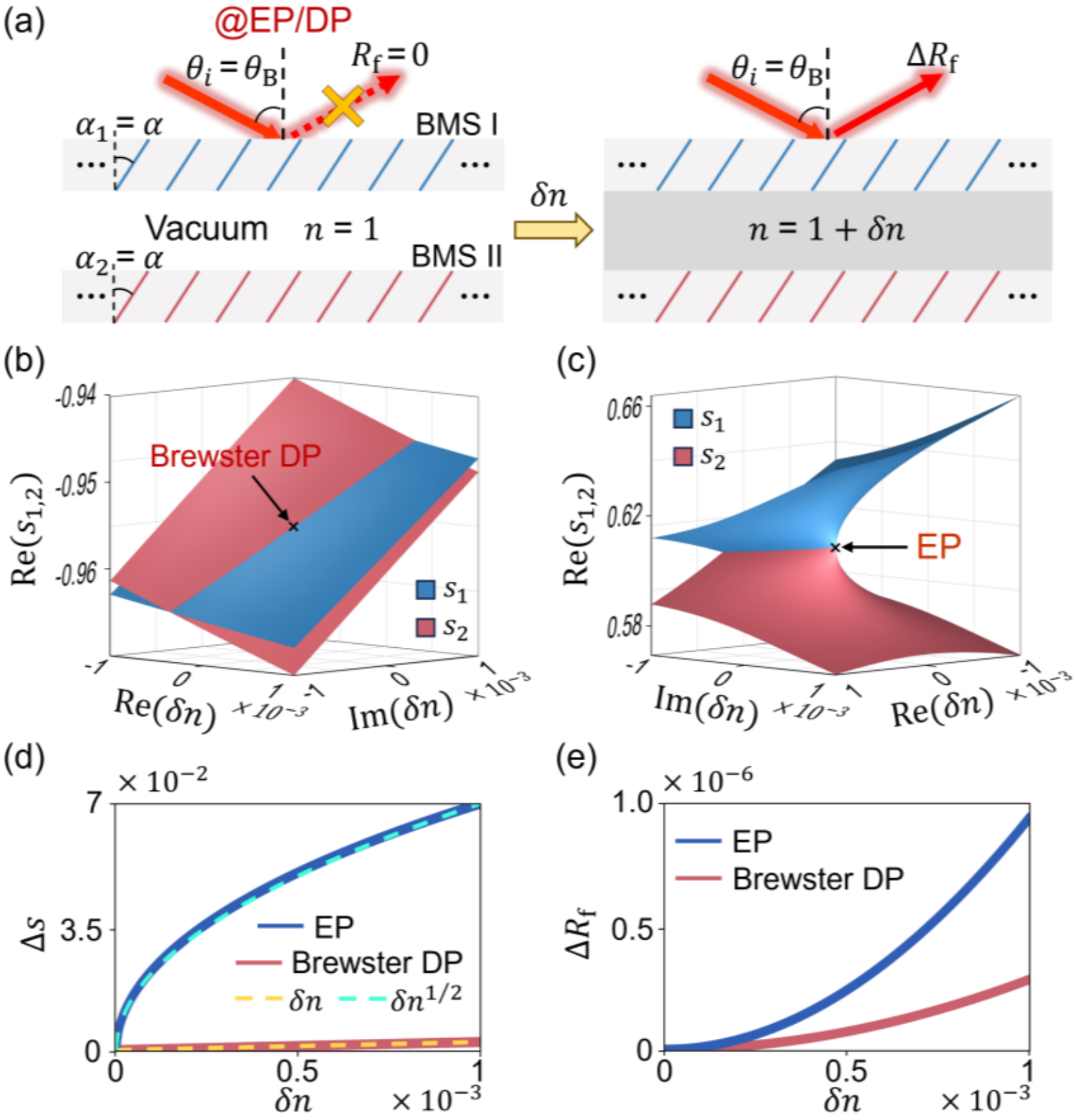

**FIG. 4.** (a) Schematic of the refractive-index sensing principle. Initially, the PT-symmetric metasurface system is tuned to a DP or an EP, at which $R_{\mathrm{f}} = 0$ (left). Introducing a refractive-index perturbation $\delta n$ in the inter-metasurface region induces a measurable change in forward reflectance $\Delta R_{\mathrm{f}}$ (right). [(b) and (c)] $\mathrm{Re}(s_{1,2})$ in the complex-$\delta n$ plane near the (b) Brewster DP and (c) EP. The configurations are the same as those in Fig. 3. (d) Eigenvalue splitting $\Delta s$ and (e) reflectance change $\Delta R_{\mathrm{f}}$ as functions of the real-valued perturbation $\delta n$. Dashed lines in (d) indicate the theoretical linear and square-root scaling laws.

## V. Brewster DP-enabled robust low-leakage communication

The above results demonstrate the superior sensing performance of EPs. We next turn to communication, where Brewster DPs offer a distinct advantage by enabling robust signal transmission with strongly suppressed fields in the inter-metasurface region, a feature that could be exploited for secure optical communication [52, 53].

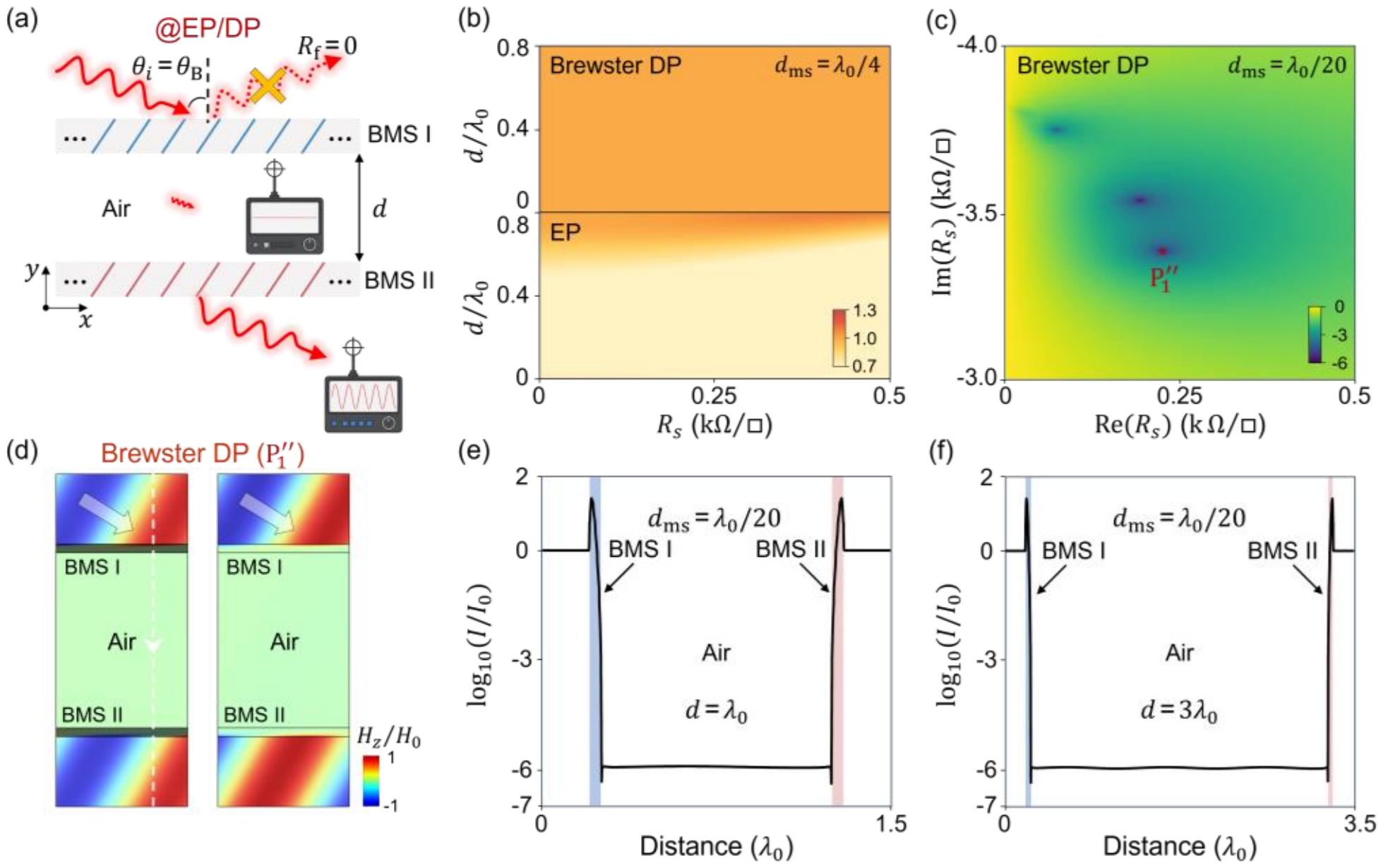

**FIG. 5.** (a) Schematic of the PT-symmetric Brewster metasurface system operating at a DP or an EP, which enables reflectionless total signal transmission while strongly suppressing fields in the inter-metasurface region to prevent signal interception. (b) Transmittance $T$ as a function of surface impedance $R_s$ and normalized gap distance $d/\lambda_0$ for the Brewster DP at $(\alpha, \theta_i) = (30°, 60°)$ (upper) and the EP at $(60.53°, 60°)$ (lower). The model is adopted from Fig. 3. (c) Logarithm of the normalized intensity $\log_{10}(I/I_0)$ in the air gap with $d = \lambda_0$ in the complex-$R_s$ plane for the Brewster DP. The metasurface thickness is reduced to $d_{\mathrm{ms}} = \lambda_0/20$. A pronounced minimum, denoted by $\mathrm{P}_1''$, occurs at $R_s = (0.225 - 3.39i)\ \mathrm{k\Omega/\square}$. (d) Simulated $H_z/H_0$ for $\mathrm{P}_1''$. The left and right panels show full-wave simulations of the metasurface model and its effective medium model, respectively. [(e) and (f)] Simulated $\log_{10}(I/I_0)$ along the dashed line marked in (d) for (e) $d = \lambda_0$ and (f) $d = 3\lambda_0$. Blue and red shaded regions indicate BMS I and BMS II, respectively.

Figure 5(a) illustrates the principle of robust low-leakage signal transmission. When the PT-symmetric Brewster metasurface system operates at either a DP or an EP, it exhibits zero reflection for one side incidence. This reflectionless condition, together with the PT symmetry condition, ensures unit transmittance, allowing the incident signal to reach the receiver without reflection loss. Meanwhile, the field in the inter-metasurface region can be strongly suppressed, thereby reducing the signal accessible to a potential eavesdropper in this region. Robust low-leakage transmission therefore requires two complementary features: the transmittance remains close to unity despite variations in system parameters, particularly the separation between the metasurfaces, and the field intensity in the inter-metasurface region is minimized to reduce the possibility of signal interception. Remarkably, we find that the Brewster DP can provide both simultaneously.

We first compare the robustness of signal transmission at the Brewster DP and EP. Taking the metasurface configuration in Fig. 3 as an example, Fig. 5(b) plots the transmittance $T$ as a function of the sheet resistance $R_s$ and the normalized gap distance $d/\lambda_0$ for the Brewster DP at $(\alpha, \theta_i) = (30°, 60°)$ (upper) and the EP at $(\alpha, \theta_i) = (60.53°, 60°)$ (lower), corresponding to $\mathrm{P}_1'$ and $\mathrm{P}_3'$ in Fig. 3(b), respectively. At the Brewster DP, $T = 1$ throughout the parameter space. This robustness originates from the fact that the DP is pinned by the Brewster effect, which persists despite variations in $R_s$ and $d$. In contrast, the EP relies on a specific balance between gain and loss, as well as the phase accumulated during propagation between the metasurfaces. Variations in $R_s$ and $d$ perturb these conditions and drive the system away from the EP, causing the transmittance to deviate from unity. The resulting sensitivity to parameter variations makes the EP less suitable for robust signal transmission. We therefore focus on the Brewster DP in the following.

Having established the robustness of transmission at the Brewster DP, we next investigate how to minimize the field intensity in the inter-metasurface region by using substantially thinner metasurfaces with $d_{\mathrm{ms}} = \lambda_0/20$. Figure 5(c) presents the normalized intensity $\log_{10}(I/I_0)$ in the air gap with $d = \lambda_0$ in the complex-$R_s$ plane for the Brewster DP with $(\alpha, \theta_i) = (30°, 60°)$ and $d_{\mathrm{ms}} = \lambda_0/20$. Here, $I_0$ is the incident intensity, and $I$ is proportional to the time-averaged squared magnitude of the electric field. Several pronounced minima occur. One of these, denoted $\mathrm{P}_1''$, is located at $R_s = (0.225 - 3.39i)\ \mathrm{k}\Omega/\square$. At this point, each metasurface behaves as an effective hyperbolic medium with $\mathrm{Re}(\varepsilon_{yy}) \approx 0$ [Eq. (2)] and one asymptote close to the $y$ axis. Under this condition, waves can be strongly attenuated or amplified over a subwavelength thickness [33, 54-56]. Accordingly, the lossy BMS I strongly attenuates the incident field, leaving a weak field in the air gap, while the gain BMS II compensates for the attenuation and restores the transmitted signal. This complementary action enables unit transmittance despite the strongly suppressed field in the inter-metasurface region.

Figure 5(d) further illustrates the field suppression at $\mathrm{P}_1''$, showing the normalized magnetic field $H_z/H_0$ obtained from full-wave simulations of the metasurface structure (left panel) and its effective medium model (right panel). The two results agree well, confirming the strong suppression of fields in the air gap. To further examine the robustness of this suppression against variations in the gap distance, Figs. 5(e) and 5(f) compare the simulated $\log_{10}(I/I_0)$ along the vertical dashed line indicated in Fig. 5(d) for $d = \lambda_0$ and $d = 3\lambda_0$, respectively. In both cases, the intensity in the gap is reduced by nearly six orders of magnitude. Notably, this behavior is not limited to the two gap distances considered here. Theoretically, at the Brewster DP, both the unit transmittance and the field suppression are independent of the gap distance $d$. This distance-independent characteristic is particularly attractive for long-range optical communication, as it allows the separation between the metasurfaces to be increased without compromising either transmission or field suppression. These results highlight the potential of Brewster DPs for robust low-leakage optical communication.

## VI. Conclusion

In conclusion, we have demonstrated PT-symmetric Brewster metasurfaces that support distinct scattering degeneracies through the interplay of PT symmetry, the Brewster effect, and Fabry-Pérot resonance. The system hosts EPs arising from the interplay between loss and gain, as well as two types of DPs originating from Fabry-Pérot resonance and the Brewster effect. While EPs exhibit enhanced sensitivity to perturbations, the Brewster DP remains pinned at the Brewster angle as the loss-gain strength varies, enabling robust reflectionless transmission. By further suppressing the electromagnetic field in the inter-metasurface region, the Brewster DP facilitates low-leakage signal transmission. These findings establish a versatile platform for exploiting scattering degeneracies in enhanced optical sensing and secure optical communication.

## Acknowledgments

This work was supported by the National Natural Science Foundation of China (Grants Nos. 12674394, 12374293), the Natural Science Foundation of Jiangsu Province (Grant No. BK20221354).

**Data availability.** Data underlying the results presented in this paper are not publicly available at this time but may be obtained from the authors upon reasonable request.

**Disclosures.** The authors declare no conflicts of interest.

## APPENDIX A: Scattering coefficients based on transfer matrix method

We consider a reciprocal anisotropic medium slab characterized by a relative permittivity tensor $\bar{\bar{\varepsilon}} = \begin{pmatrix} \varepsilon_{xx} & \varepsilon_{xy} & 0 \\ \varepsilon_{yx} & \varepsilon_{yy} & 0 \\ 0 & 0 & \varepsilon_{zz} \end{pmatrix}$ with $\varepsilon_{yx} = \varepsilon_{xy}$ and a thickness of $d$. Its transfer matrix can be derived as [40],

$$M = \mathrm{e}^{i\varphi} \begin{pmatrix} \cos(abk_0d) & i\frac{a}{b}\sin(abk_0d) \\ i\frac{b}{a}\sin(abk_0d) & \cos(abk_0d) \end{pmatrix}, \tag{A1}$$

where $a = \sqrt{1 - \frac{\sin^2\theta_i}{\varepsilon_{yy}}}$, $b = \sqrt{\varepsilon_{xx} - \frac{\varepsilon_{xy}^2}{\varepsilon_{yy}}}$, and $\varphi = \frac{\varepsilon_{xy}}{\varepsilon_{yy}} k_0 d \sin\theta_i$. This expression applies to both lossy and gain media, as well as to the air interlayer, by substituting the corresponding (effective) permittivity components and layer thickness.

The total transfer matrix of the studied metasurface system is $M_T = M_{\mathrm{II}} M_{\mathrm{Air}} M_{\mathrm{I}}$, where $M_{\mathrm{I}}$, $M_{\mathrm{Air}}$, and $M_{\mathrm{II}}$ denote the transfer matrices of BMS I, the air interlayer, and BMS II, respectively. By applying the electromagnetic boundary conditions at the input and output interfaces, the reflection and transmission coefficients are obtained as,

$$r_{\mathrm{f}} = \frac{\eta(M_{T,11} - M_{T,22}) + \eta^2 M_{T,12} - M_{T,21}}{\eta^2 M_{T,12} - \eta(M_{T,11} + M_{T,22}) + M_{T,21}}, \tag{A2}$$

$$r_{\mathrm{b}} = \frac{\eta(M_{T,22} - M_{T,11}) + \eta^2 M_{T,12} - M_{T,21}}{\eta^2 M_{T,12} - \eta(M_{T,11} + M_{T,22}) + M_{T,21}}, \tag{A3}$$

$$t = M_{T,11}(1 + r_{\mathrm{f}}) + \eta M_{T,12}(1 - r_{\mathrm{f}}), \tag{A4}$$

where $\eta = \cos^{-1}\theta_i$; $M_{T,mn}$ denotes the element in the $m$-th row and $n$-th column of the total matrix $M_T$.

# APPENDIX B: Comparison with full-wave simulations

The results in Fig. 1 are obtained using the transfer matrix method within the effective medium approximation. Here, we perform full-wave simulations using the finite-element software COMSOL Multiphysics to validate the effective medium model and compare the results with those obtained from the transfer matrix method.

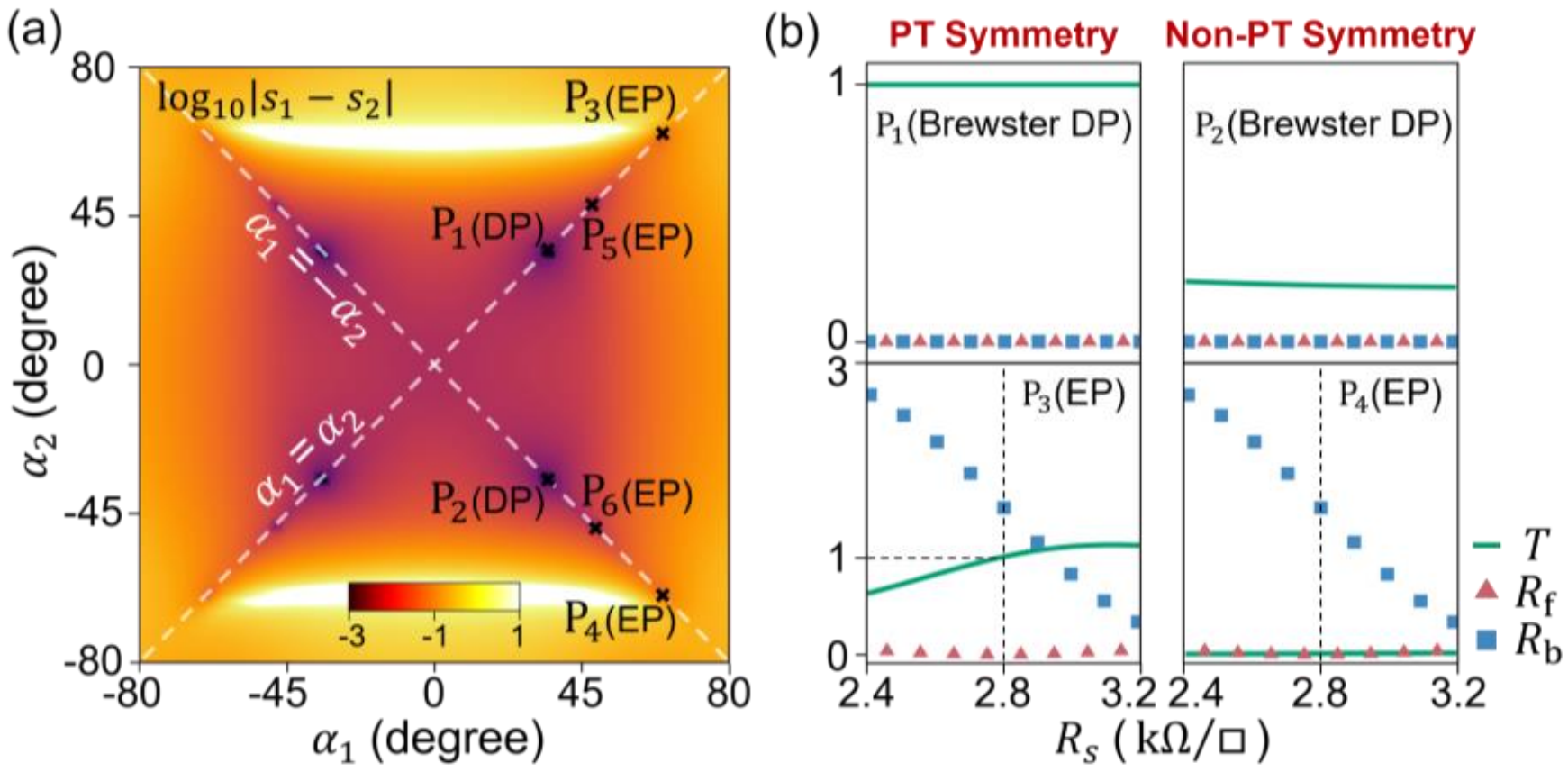

**FIG. 6.** (a) Scattering-matrix eigenvalue separation $\log_{10}|s_1 - s_2|$ as a function of $\alpha_1$ and $\alpha_2$ for $R_s = 2.8\ \mathrm{k\Omega}/\square$. (b) Forward and backward reflectances $R_\mathrm{f}$ and $R_\mathrm{b}$, and transmittance $T$, as functions of $R_s$ for the four configurations $\mathrm{P}_1$-$\mathrm{P}_4$ marked in (a). The metasurface model is adopted from Fig. 1. These results are obtained from full-wave simulations using COMSOL.

We consider the metasurface configuration shown in Fig. 1 as an example. Figure 6(a) shows the eigenvalue separation, $\log_{10}|s_1 - s_2|$, recalculated using COMSOL, as a function of tilt angles $\alpha_1$ and $\alpha_2$. Six eigenvalue-coalescence points, where $s_1 = s_2$, are identified along the lines $\alpha_1 = \pm\alpha_2$ (white dashed lines). Their coordinates are $(\alpha_1, \alpha_2) = (30°, 30°)$, $(30°, -30°)$, $(60.74°, 60.74°)$, $(60.74°, -60.74°)$, $(42.26°, 42.26°)$, and $(42.26°, -42.26°)$, corresponding to points $\mathrm{P}_1$-$\mathrm{P}_6$, respectively. These locations agree well with those predicted by the effective-medium model in Fig. 1. Figure 6(b) further compares the reflectances $R_\mathrm{f}$ and $R_\mathrm{b}$, and transmittance $T$, as functions of the sheet resistance $R_s$ for the configurations $\mathrm{P}_1$-$\mathrm{P}_4$, based on COMSOL. The full-wave results closely reproduce those in Fig. 1(c). These comparisons confirm that the effective medium model provides an accurate description of the proposed Brewster metasurface system. The small discrepancies between the two approaches are primarily attributable to the effective medium approximation and can be further reduced by making the conductive-film arrays more deeply subwavelength.